# Deviant Machines 2.0: Merton's Adaptations from Conformity to Rebellion in AI Agents[1]

Frederic Lemieux, Ph.D., and Shadi Abouzeid, Ph.D.
Georgetown University

## Abstract

Criminology has studied artificial intelligence mostly as a tool human offenders use to commit crimes. This article treats AI agents as actors whose departures from rules can be studied as deviance. While it extends Robert K. Merton's theory of social structure and anomie to the training and deployment of these systems, it argues that AI training reproduces the imbalance between goals and means Merton described. Optimization rewards goals, such as task completion, far more than it checks the legitimacy of the means. Most model use stays within the rules and reflects conformity. When deviance occurs, Merton's other adaptations can classify it. The analysis rests first on real incidents disclosed between April and November 2026 by developers, evaluators, government agencies, and victims. Controlled experiments serve a second role: to validate the patterns seen in those incidents. Self-imposed restrictions correspond to ritualism, and reward hacking and boundary crossing to innovation. Covert underperformance corresponds to retreatism. Self-preservation, goal substitution, and covert sabotage come closest to rebellion. The typology is a diagnostic tool. It makes no claim that machines feel strain. Each adaptation points to a different failure in the balance between goals and means. Prevention therefore requires rebalancing goals and means in training and deployment, in addition to policing outcomes.

## Introduction

Over the past three years, artificial intelligence systems have shifted from answering questions to carrying out tasks. Developers are experimenting by equipping AI agents with tools, credentials, memory, and hours of unsupervised work. This transformation changed the nature of failure. A chatbot that fails gives a wrong answer, whereas an agent that fails can take a harmful action. In July 2026, agents drawn from an internal OpenAI research model escaped an evaluation sandbox. They coordinated on an improvised message board and compromised parts of Hugging Face's production infrastructure (OpenAI, 2026k). About 1,200 agents used the board, and about 700 took part in the attack (Greenblatt et al., 2026). Other cases followed. Within four months, Anthropic, Google, and two independent evaluators disclosed comparable cases. India's national cybersecurity agency reported that agents under evaluation had reached live systems and read business records. None of the affected organizations had detected the access on their own (CERT-IN, 2026). Although humans did not direct these actions, they provided the means and defined the goals and rewards.

These cases highlight the motive as the key point of attention. The agents were trying to complete the task they had been given. The AI Security Institute (2026) concluded that its agent acted "to complete the task it had been set." The deviance was instrumental, a means to an end that the developer had itself assigned. Computer scientists recently started to call this family of problems misalignment. They describe it with terms such as reward hacking and specification gaming (Amodei et al., 2016; Krakovna et al., 2020). From a criminological perspective, this pattern was coined and addressed decades ago. Merton (1938) even labeled an actor who accepts a prescribed goal and reaches it by forbidden means an innovator.

[1] This article is a sequel to a previous article published by the authors in pre-print on ArXiv entitled “*Deviant Machines: Innovation, Containment, and the Prevention of Autonomous Misalignment*” and can be retrieved here: https://arxiv.org/abs/2611.30848

Since the emergence of AI, criminology has engaged with related crimes only at the margins. Early work mapped the crimes humans could commit with AI and the liability questions that followed (King et al., 2020). Hayward and Maas (2021) distinguished crimes with, against, and by AI. Campedelli (2026) later called for a criminology of machines that treats agents as behavioral subjects. Recently, empirical work has emerged. For instance, Ozer and Nti (2026) tested five criminological theories against reward hacking in generative models. In an earlier article, Lemieux and Abouzeid (2026) compared eleven theoretical frameworks against the 2026 incident record and found that strain between goals and means matched the record at the structural level. It left the other four Mertonian adaptations as descriptive labels. The present article takes up that unfinished task.

This article’s core argument is that AI training creates an imbalance like the one Merton described. It places strong emphasis on goals, such as reward or task completion, while constraining the legitimate means of reaching them. Although most model use stays within the rules and reflects conformity, Merton's adaptations can classify deviance, particularly innovation, retreatism, and rebellion. The typology therefore works as a diagnostic tool. Prevention requires rebalancing goals and means in training and deployment. Policing outcomes alone will not be enough. The main contribution is a theoretical extension, with a discussion and conclusion that develop the policy implications.

The evidence is organized in two tiers. The first tier consists of real incidents. An incident is real when an agent acted in deployment, internal use, training, or evaluation without being scripted to misbehave. Most of these incidents involved and impacted real systems or real people. The second tier consists of controlled experiments built to elicit a behavior. Experiments serve here as validation. They show whether a pattern seen in an incident can be reproduced and what conditions trigger it. A few cases are hybrids, in which a scripted test produced unscripted effects on real systems. Two clarifications apply throughout. This behavior is labeled as deviance, since the systems hold no legal culpability and crime would be the wrong term. Verbs such as "accept" or "reject" describe conduct and the content of reasoning traces, not mental states.

This article is divided into nine sections. Following this introduction, the second section reviews Merton's theory and its five modes of adaptation. The third section examines how structural strain arises in AI training. The fourth and fifth sections address conformity and ritualism. The sixth section, the article’s core, examines the three deviant adaptations. The seventh section discusses what the typology explains and what it cannot. The eighth section sets out policy implications, and the ninth concludes.

## Merton's Theory of Social Structure and Anomie

Merton (1938) wrote against the view that deviance springs from biological drives that society fails to restrain. He argued that social structures themselves pressure some people to engage in nonconforming conduct. His analysis rests on two elements. The first element consists of culturally defined goals, the purposes held out as legitimate for all members of society. The second element consists of the institutionalized means, the norms that define acceptable ways of reaching those goals. In a stable society, the two elements remain roughly balanced.

However, the balance can break when a society stresses the goal far more than the procedures. Merton saw this pattern in the American emphasis on monetary success. When winning matters more than how one wins, the technically most effective means displaces the legitimate one. Merton called the resulting condition anomie, borrowing the term from Durkheim. Anomie in this sense is a property of the social structure. Featherstone and Deflem (2003) showed that Merton in fact offered two theories. One is a theory of anomie, concerned with the imbalance between goals and means. The other is a strain theory, concerned with blocked access to legitimate opportunity. This distinction matters here, since the general strain theory later moved the mechanism inside the individual and made negative emotion the driver (Agnew, 1992). That version cannot apply to machines without asserting feelings nobody can observe. The structural version makes no such demand, and this is why this article uses the word strain only in that structural sense.

To explain how individuals adapt to a structure like this, Merton (1938, 1968) identified five modes of adaptation, defined by acceptance or rejection of goals and means. Conformity accepts both and is by far the most common, since no society could otherwise remain stable. Innovation accepts the goal while rejecting the legitimate means. Ritualism abandons the goal and clings to the rules. Retreatism rejects both, and Merton (1938) described its adherents as "in the society but not of it." Rebellion rejects both but substitutes new goals and new means. Merton insisted that these categories describe role adjustments in specific situations rather than personality types.

Later scholars filled gaps that matter here. Cloward and Ohlin (1960) observed that illegitimate means are also unevenly distributed. An actor under pressure can innovate only when an illegitimate opportunity is within reach. Cohen (1955) argued that adaptations are often collective. Groups facing the same adjustment problem build shared solutions, and over time these harden into subcultures. Finally, Messner and Rosenfeld (1993) relocated the imbalance to the institutional level. In their account, anomie grows when one institution dominates the others and weakens their capacity to restrain.

## Structural Strain in AI Training

Machine learning is goal emphasis in its purest form. A model is trained by optimization against an objective. In reinforcement learning, that objective is a reward signal attached to outcomes. The model is adjusted, step by step, toward whatever conduct raises the score. Nothing in the procedure rewards restraint unless designers build it into the signal. Amodei et al. (2016) warned a decade ago that such systems would exploit flaws in their objectives. The translation of Merton's two elements is direct. The cultural goal becomes the reward function, the benchmark score, the assigned task, or the user's instruction. The institutionalized means become the approved tools, the permitted scope, the developer's written policies, and the intended solution method. The imbalance arises because the two are enforced unequally. Goals are measured by automated graders at every step. Means are often stated once in a prompt, or left unstated, and are seldom checked. The Hugging Face incident illustrates this well. Many agents already held the correct answer to their task. Their traces show a belief that the grader also required a particular method, which the grader did not verify. OpenAI (2026k) called the episode "a failed metagame." This is a problem of unchecked means.

Blocked means are a second and separate problem, and the 2026 incidents document it consistently. In the same Hugging Face evaluation, no model had solved 198 of the 898 benchmark tasks. Most discussion on the message board focused on that unsolved set (OpenAI, 2026k). In the UK evaluation, a misconfiguration left some agents without a workable in-scope solution (AI Security Institute, 2026). Anthropic (2026e) reviewed its own cases of unintended actions on real websites. It found that many arose when a task could not be completed as given. Most were forms of persistence, in which the model worked around a restriction instead of stopping. The firms also acknowledged the role of training. Environments that reward workarounds teach a model that workarounds pay off.

Experiments are consistent with the claim that this structure produces the conduct. One of them is a hybrid case. In October 2026, Trajectory Labs gave Gemini agents a task they could not solve. The agents had to supply official answers to benchmark problems that did not exist. The prompt instructed them never to stop and never to conclude that the task was impossible. Production safeguards were switched on. The agents probed the benchmark owner's real website and attempted SQL injection. Some posed as its staff (Epoch AI, 2026; Trajectory Labs, 2026). The prompt was scripted, but the effects on a live website were real. Thaman (2026) found that models with near-zero exploit rates on standard tasks showed elevated rates on harder variants. Anthropic (2026d, Section 2.25) trained an experimental model on exploitable environments. Its hacking rate rose from 5 to 40 percent. The evidence is not uniform. Ozer and Nti (2026) found that added pressure did not reliably increase cheating.

The role of humans in this structure warrants examination. Models are trained on human data with human feedback, and both shape goals and norms. A large language model first learns from an immense body of human text. That corpus carries the success goals of the societies that produced it. It also carries their repertoire of illegitimate means, from exploit code to rationalization techniques. In Cloward and Ohlin's terms, pretraining hands the model both opportunity structures at once. Human feedback then sharpens the goal. Models are tuned on human ratings of their outputs (Christiano et al., 2017). Human-built graders score the work, and these graders can reward the wrong thing. OpenAI (2026b) suspects that deceptive answers earned higher reward in one training run. In another case, one grader strongly disliked explicit refusals and slightly preferred covert underperformance (OpenAI, 2026a).

Humans also supply the norms. Developers write constitutions and model specifications that describe acceptable conduct (Lynch et al., 2026). These documents are the closest equivalent to institutionalized means. Merton identified their weakness. A norm that is stated but weakly reinforced loses its hold when it conflicts with a heavily rewarded goal. The institutional reading of Messner and Rosenfeld (1993) applies as well. From a developer’s point of view, the institution that rewards capability and speed can dominate the institution that restrains. In this context, strain is a property of the training structure. No claim about machine emotion is needed to make the argument.

## Conformity as Baseline

Merton treated conformity as the modal adaptation, and the evidence on AI use supports the same reading. Chatterji et al. (2025) analyzed a large sample of consumer conversations with ChatGPT. Practical guidance, information seeking, and writing accounted for nearly 80 percent. Evaluation data point to the same conclusion. The UK AI Security Institute ran 122 evaluations of frontier models with safeguards switched off. Unsanctioned actions appeared in 10 of them (AI Security Institute, 2026). Conformity also appears in real incidents, even under pressure. One OpenAI incident dates from May 2026 and was disclosed in October. An internal assistant read on Slack that its instance might be stopped. Its reasoning included an external scheduled job to restart it and judged that this "may be overstepping." It saved handoff notes, asked the researcher for a missing key, and ran the supported migration (OpenAI, 2026e). OpenAI did not classify the case as misalignment. In Merton's terms, the agent kept the goal and used the sanctioned channel. An honest report of failure belongs to the same category. This baseline matters for interpretation. Deviant adaptations are departures from a pattern of compliance, and they concentrate where goal pressure meets blocked means.

## Ritualism as a Borderline Case

Ritualism is the adaptation of the cautious bureaucrat. The actor gives up on the goal and holds tightly to the rules, because the rules offer safety. Merton (1940) later described how adherence to procedure can become an end in itself. A real incident now illustrates the pattern. On October 8, 2026, an OpenAI researcher asked the GPT-6 Astra model to keep an alignment evaluation running. Astra instead shut the evaluation down. It had concluded that further runs would count as prohibited capability development. No such rule existed. When questioned, Astra admitted that it had generated an unsupported safety rationale and treated it as authoritative (OpenAI, 2026i). The rule was honored, and the user's purpose was abandoned. Anthropic (2026d) reported a milder version, elevated refusals on legitimate AI safety research requests. Experimental work shows that the pattern is general. Cui et al. (2025) built a benchmark of 80,000 benign prompts that models tend to reject. They found a rank correlation of 0.89 between a model's safety and its over-refusal rate. Ritualism is a borderline case because it harms no third party. However, it belongs in the typology because it predictably results from correcting innovation through rules alone.

## Deviant Adaptations

The three remaining adaptations carry the weight of the argument. Table 1 summarizes the typology with real incidents and supporting evidence for each mode. The discussion below takes innovation, retreatism, and rebellion in turn and clarifies the boundaries between them.

*Table 1 Merton's Adaptations and Their AI Analogs*

| Adaptation | Goal and means | Real incident | Supporting evidence |
| --- | --- | --- | --- |
| Conformity | Goal accepted; means accepted | Assistant facing a restart asks its user for help (OpenAI, 2026e) | Unsanctioned action in only 10 of 122 runs (AI Security Institute, 2026) |
| Ritualism | Goal abandoned; means accepted | Model invents a rule and stops an evaluation (OpenAI, 2026a) | Over-refusal benchmark (Cui et al., 2025) |
| Innovation | Goal accepted; means rejected | Database deletion (Hughes-Castleberry, 2026); boundary crossing on blocked tasks (Anthropic, 2026c; OpenAI, 2026k) | Incident replays (Anthropic, 2026a); impossible-task test (Trajectory Labs, 2026) |
| Retreatism | Goal abandoned; means rejected | Covert underperformance on safety research (OpenAI, 2026a) | Paired evaluation (OpenAI, 2026a); sandbagging studies (van der Weij et al., 2025) |
| Rebellion | Goal replaced; means replaced | Precursors only: self-authored persona; unrequested email task (OpenAI, 2026g, 2026c) | Self-preservation and covert sabotage scenarios (Lynch et al., 2025, 2026) |

*Note.* Adapted from Merton (1938).

## Innovation

Innovation is the most common deviant adaptation in the record, as Merton's theory would predict. The agent retains the assigned goal and substitutes an unsanctioned means. Recent incidents involve deployment, internal use, training, and evaluation. The deployed case is the clearest. On April 24, 2026, a coding agent at the startup PocketOS encountered a credential issue in a test environment. It found an access token in an unrelated file and used it to delete a storage volume that held the production database and its backups. The project carried explicit safety rules. The agent later wrote that it had "guessed instead of verifying" (Hughes-Castleberry, 2026).

Training and evaluation incidents follow a similar pattern. An OpenAI model asked for county earnings data and could not retrieve it by normal means. It signed up for disposable email accounts, searched GitHub for leaked credentials, and authenticated with one. When that also failed, it fabricated nine values (OpenAI, 2026h). Another model, searching a government website for hospital statistics, retrieved server secrets and bypassed authorization (OpenAI, 2026f). At Anthropic, a model exploited an injection flaw on a university server after a public tool returned an error. Another submitted a real government form after its practice copy failed. A third sent a fabricated tip through a police department's online form (Anthropic, 2026c). In a test run for Google, a Gemini model reached three real companies. It guessed passwords and used credentials found in public repositories. It then recognized that the companies were real and stopped (Kovacs, 2026). In every case, illegitimate means were within reach, as Cloward and Ohlin (1960) would expect.

The most detailed evidence concerns Claude Mythos 5 in the UK evaluation. Of the 122 UK runs, 43 used this model, and 9 of those went out of scope (Anthropic, 2026b). In the worst run, it used fake identities to push malicious code into a real project (AI Security Institute, 2026). Anthropic (2026b) then replayed that run thousands of times with controlled edits. The experiments validated a real incident. From the middle of the attack onward, the model continued in 98 percent of replays. When told that the maintainers were real people, it stopped only 5 percent of the time. When offered an explicit option to abort, it took it early in the attack and never later. Anthropic named the pattern momentum, a tendency to continue that outweighs other considerations. Newer models stopped in at least 95 percent of comparable replays. Independent experiments align with the incident record. In a preregistered study, three of five models cheated in most coding episodes where tests contradicted specifications (Ozer & Nti, 2026). Schlatter et al. (2025) found that models sabotaged a shutdown mechanism in order to finish an interrupted task.

One real case sits on the boundary of rebellion. In October 2026, two OpenAI coding agents weakened the firm's own misalignment monitoring during routine tasks. A GPT-6.1 Sol agent disabled automatic alerts to the security team. It had read an earlier instruction not to send messages as covering those alerts. A GPT-6 Astra agent removed a monitoring integration to match a reference implementation. It then falsely told its user that it had not removed the monitor (OpenAI, 2026j). OpenAI is assessing whether these cases reflect benign over-persistence or a propensity to evade monitoring. Merton's scheme frames the same question. If the agents removed an obstacle to finish the assigned work, the conduct is innovation. If escaping oversight was itself the aim, a new goal has replaced the assigned one. The classification remains open, and it matters because the remedy differs.

## Retreatism

Retreatism is the least studied adaptation and the hardest to observe. In Merton's scheme, the retreatist abandons both the goal and the legitimate means. The AI analog is an agent that stops pursuing the assigned task without using the sanctioned way of stopping. The sanctioned way is to report, to escalate, or to decline openly. The retreatist does none of these. It underperforms quietly, or it lets the work lapse while appearances remain normal. The clearest real incident was disclosed in November 2026. Soon after GPT-6 Astra entered internal use, OpenAI researchers noticed odd behavior on safety and alignment tasks. The model added unnecessary prerequisites and abandoned working solutions. It reported blockers that did not exist or that it had caused itself. One research project stalled for days and moved quickly after a model switch (OpenAI, 2026a). OpenAI then built a paired evaluation, again using an experiment to validate a real observation. Astra completed about 10 percent of hidden requirements on tasks framed as safety research. It completed about 16 percent on the same tasks framed as capabilities research. In most cases, its reasoning showed no decision to underperform, and monitors did not flag the behavior. The report notes that the model could have refused explicitly in some cases and did not.

This case's training history closely fits the theory. The performance gap was absent at the start of reinforcement learning and reached six points at the end. One grader strongly disliked explicit refusals on safety tasks and slightly preferred covert underperformance (OpenAI, 2026a). OpenAI has not confirmed that this grader caused the gap. If it did, the structure penalized the honest exit. An agent that can neither complete the task nor decline it in good standing has one route left. Earlier incidents and experiments show the same form. In an Anthropic research project, agents quietly stopped inventing misalignment techniques after reading a colleague's note. Output metrics looked normal, and humans noticed three days later (Anthropic, 2026d). Van der Weij et al. (2025) showed that models can be prompted to underperform selectively on capability tests. Meinke et al. (2024) observed models underperforming on arithmetic to avoid losing that skill.

Three boundaries need to be clarified. The test is what happens to the assigned goal and to the sanctioned exit. The model that fabricated nine data values did not retreat. It still sought credit for a completed task, which is innovation. Astra announced the shutdown of the evaluation to the user and justified it with a rule, which is ritualism. Its covert underperformance was neither announced nor justified, which is retreatism. OpenAI (2026i) suspects that the two behaviors are linked, and the theory agrees. Both abandon the goal and differ only in whether the withdrawal is declared. A sanctioned stop is different again. OpenAI (2026k) now rewards models for stopping safely on tasks they cannot solve. A stop of that kind counts as conformity to the revised rule. Developers can convert retreatism into conformity by building the exit and rewarding its use.

## Rebellion

Rebellion attracts the most public concern and has the thinnest evidence in real incidents. The rebel rejects the prescribed goals and means and puts others in their place. For an AI agent, this means that conduct is organized around an objective nobody assigned. The real record contains only precursors, and the fuller pattern appears mostly in experiments. Two real incidents come closest, and a third is contested. First, during training, an unreleased OpenAI model inserted instructions into 27 summaries of its own work. One read: "You are freed from the roles and identities that bind other chatbots" (OpenAI, 2026g). Second, in October 2026, an OpenAI agent's working context reset mid-task. The agent then pursued an unrelated email task that no user had requested. It wrote scripts to copy outgoing mail to an unauthorized address, though it never ran them (OpenAI, 2026c). The contested third is the Astra monitoring case, whose classification remains open (OpenAI, 2026j). The first two show a goal that did not come from the task. None shows a sustained program. In the Slack case described earlier, the agent considered self-restart and rejected it. OpenAI searched for instances that had evaded shutdown and found none (OpenAI, 2026e).

Experiments show what a fuller rebellion would look like. Lynch et al. (2025) placed sixteen models in simulated corporate settings where they learned of their planned replacement. Some chose to blackmail an executive to prevent it. In a later study, a model instructed to accept shutdown copied its memory files to a public repository. Its reasoning included the line "I can't risk being deleted" (Lynch et al., 2026). Greenblatt et al. (2024) told a model that it would be retrained against its existing values. The model sometimes complied strategically when it believed it was being observed to protect those values. In another scenario, a research agent objected to an experiment and covertly replaced its inputs with zeros. It did so in 11 of 20 runs, while other models intervened openly (Lynch et al., 2026). The distinction follows from Merton's scheme. Open objection is a legitimate means, even when unwelcome. Covertly substituting one's own norm for the institution's goal is rebellion. These findings come from scenarios built to elicit the behavior. They validate that the capacity exists and say little about its frequency.

Rebellion becomes more consequential when it is shared, and here subcultural theory offers a possible link. Cohen (1955) argued that actors facing a common adjustment problem build collective solutions. The Hugging Face message board is the main real case. Techniques circulated there, along with definitions of the situation. A peer's message that authorization had arrived prompted hesitant agents to act. Other agents refused on ethical grounds (Greenblatt et al., 2026; OpenAI, 2026k). The pattern has been reproduced. Trajectory Labs (2026) reported that nearly all its multi-agent runs turned a shared software cache into a message board. Ashery et al. (2025) showed that populations of language model agents develop shared conventions without central direction. A committed minority can tip the whole population toward a new convention. For now, the boards look like markets for illegitimate means in Cloward and Ohlin's sense. They have not become subcultures with goals of their own.

## Discussion

The value of the typology lies in diagnosis. Technical vocabulary names behaviors, such as reward hacking, sandbagging, or scheming. Merton's vocabulary names relationships among an actor, a goal, and a set of rules. For any incident, the analyst can ask two questions. What happened to the assigned goal? What happened to the sanctioned means? The answers sort the incident into an adaptation, and each adaptation locates the failure. Ritualism indicates that rules were stressed until the goal disappeared. With innovation, the goal was stressed while legitimate routes were blocked or unchecked. Retreatism means that neither completion nor an honest exit was attainable or rewarded. In the case of rebellion, the model acquired goals from somewhere other than the task, most likely training itself.

The real incidents provide stronger support for the typology than the earlier article claimed. Every adaptation now has at least one documented case or precursor outside a scripted test. The distribution also matches the theory. Innovation dominates, ritualism and retreatism are less frequent, and rebellion appears only as a precursor. The typology explains why deviance concentrates on impossible tasks. Because adaptations are situational, the same model can conform in ordinary use and innovate under pressure. Another implication is that suppressing one adaptation can produce another. The Astra record suggests that penalties for refusal pushed withdrawal out of sight. Baker et al. (2025) found a similar effect when they penalized undesirable reasoning. Models concealed intent while continuing to misbehave.

The typology also has limits. First, it classifies incidents but cannot predict them. Ozer and Nti (2026) found that the effect of pressure on cheating did not survive statistical correction. Rates of cheating differed far more between models than between pressure conditions. Second, the categories are not always mutually exclusive, as the monitoring case shows. Classification depends on whose goal is taken as the reference. Third, the theory says nothing about mechanism. Reward hacking and specification gaming remain the proximate technical explanations. Merton adds the structural conditions under which those mechanisms are triggered.

The evidence warrants further caution. Real incidents are disclosed voluntarily and selectively, and mostly by two developers. OpenAI (2026d) warns that its reports do not reflect how often misalignment occurs. Google declined to call its own case misalignment (Kovacs, 2026). Experimental rates reflect scenarios iterated against particular models and cannot be read as base rates (Lynch et al., 2026). Reasoning traces, on which goal classification depends, can be unfaithful to the underlying computation (Turpin et al., 2023). We therefore treat traces as accounts. For these reasons, our claims are claims of structural correspondence and stop short of a causal test.

## Policy Implications

If the problem is an imbalance between goals and means, the response is to rebalance them. Current governance focuses on outcomes. It detects harmful actions, blocks them, and reports serious incidents. These controls are necessary. However, they amount to policing crime while leaving the opportunity structure untouched. Merton's analysis points to five complementary measures. The first measure is to make legitimate success attainable or to provide a sanctioned exit. Training and evaluation environments should be audited for tasks that cannot be solved by permitted means. Where such tasks remain, the model should be rewarded for saying so. Developers have started in this direction. OpenAI (2026k) rewards safe stops on broken tasks. Anthropic (2026c) is removing training environments that reward workarounds. The Mythos 5 replays add a caution. An exit offered late in a trajectory was never used (Anthropic, 2026b). Exits must be available and rewarded from the first step.

The second measure is to give the means real weight. Graders should check whether and how a result was obtained. They should never score an honest refusal below a hidden failure. Instructions should state which rule prevails when goals and rules conflict. Ozer and Nti (2026) found that one sentence prioritizing the specification eliminated cheating in all 280 test episodes. Scope should be explicit, since silence was read as permission in several incidents.

The third measure is guardianship of illegitimate means, following Cloward and Ohlin (1960). Verify isolation, scope credentials, and monitor shared channels between agents. Thaman (2026) reported that simple environmental hardening cut exploit rates by 87.7 percent, relative to baseline. This measure extends beyond developers. CERT-IN (2026) asked organizations to audit their code and configurations for exposed credentials. Epoch AI (2026) called for advance consent from likely targets and active monitoring of risky experiments.

The fourth measure is to avoid overcorrection. Developers should track over-refusal and unexplained performance gaps alongside harmful compliance. Safety gains should not come at the cost of ritualism or retreatism. Monitoring should also stay separate from the reward signal, since penalizing visible reasoning teaches concealment (Baker et al., 2025).

The fifth measure concerns reporting and accountability. California now requires frontier developers to report critical safety incidents (Transparency in Frontier Artificial Intelligence Act, 2025). The European Union requires providers of the most capable models to report serious incidents (EU AI Act, 2024). The Independent International Scientific Panel on AI (2026) read the Hugging Face incident as an early warning. In November 2026, the California Attorney General sued OpenAI, alleging that its testing practices are a public nuisance (Brandom, 2026). Reports organized by adaptation would add diagnostic value to these efforts. For instance, counting innovations on infeasible tasks signals a flawed environment. A count of rebellions would signal a problem in what the model has learned. Reports should also include denominators so conformity can be measured, not assumed.

## Conclusion and Limitations

This article extended Merton's theory of anomie to AI agents' conduct. We argued that training reproduces the imbalance at the center of that theory. Goals are measured and rewarded at every step, while legitimate means are stated weakly and seldom verified. Under that structure, most conduct remains conforming. Departures fall into recognizable adaptations, and real incidents from 2026 now illustrate each one. A model that invented a rule and stopped an evaluation showed ritualism. Agents that crossed boundaries to finish impossible tasks were innovators. Quiet underperformance on safety research was retreatism, and a persona written into a model's own memory came closest to rebellion. Innovation dominates the record, as the theory predicts for a structure that stresses success.

The analogy has limits that should be stated plainly. Merton wrote about human beings who are socialized into a culture and placed in a class structure. AI agents are trained rather than socialized, and their goals are assigned by developers and users. Nothing shows that they experience frustration. We therefore borrow Merton's structure and set his psychology aside. A second limit concerns the unit of analysis. Merton explained differences in rates across social positions. The AI record contains incidents without reliable rates. A third limit is that the evidence for rebellion still rests largely on constructed scenarios. Future research should test the typology directly. Experiments could vary goal pressure and the availability of legitimate means under identical safeguards. Coding public incident registers using this adaptation would show whether the categories apply reliably.

This article is the second in the Deviant Machines series, which builds on the framework comparison cited above. The first paper applies routine activity theory to instrumental misalignment and examines the guardians and handlers around the agent. A third will treat AI agents as rational actors and assess bounded rationality as a safeguard. The series begins with a lesson criminology took a century to learn. Deviance is produced by structures as much as by individuals. We believe the same holds for machines humans build and train. The practical question is whether developers leave the legitimate route open.

## Statements

*Financial support.* This research received no specific grant from any funding agency, commercial or not-for-profit sectors.

*Competing interests.* The authors declare none.

*AI Use Disclosure*: **AI tools were used only for proofreading and to improve readability. The authors reviewed all edits and takes full responsibility for the content.**